\documentclass[aps,prl,reprint,superscriptaddress,floatfix,longbibliography]{revtex4-2}

\usepackage{graphicx}
\usepackage{amsmath,amssymb}
\usepackage{bm}
\usepackage{physics}
\usepackage{xcolor}
\usepackage[colorlinks=true,allcolors=blue!50!black]{hyperref}
\usepackage{booktabs}
\usepackage{tikz}       %

\graphicspath{{figures/}}

\newcommand{\kvec}{\mathbf{k}}
\newcommand{\nvec}{\mathbf{n}}
\newcommand{\qvec}{\mathbf{q}}
\newcommand{\rvec}{\mathbf{r}}

\newcommand{\psig}{\psi_0}
\newcommand{\Hk}{H_{\kvec}}
\newcommand{\Nk}{N_{\kvec}}

\newcommand{\avg}[1]{\langle #1 \rangle}      %

\newcommand{\prlsec}[1]{\textit{#1.}---}

\usepackage{soul}

\begin{document}

\title{Large scale spectroscopy of quantum matter with quasiparticle neural quantum states}

\author{Niccol\`o Baldelli}
\affiliation{CPHT, LIX, CNRS, Inria, École Polytechnique, Institut Polytechnique de Paris, 91120 Palaiseau, France.}
\affiliation{Coll\`ege de France, Universit\'e PSL, 11 place Marcelin Berthelot, 75005 Paris, France}

\author{Filippo Vicentini}
\affiliation{CPHT, LIX, CNRS, Inria, École Polytechnique, Institut Polytechnique de Paris, 91120 Palaiseau, France.}
\affiliation{Coll\`ege de France, Universit\'e PSL, 11 place Marcelin Berthelot, 75005 Paris, France}
\affiliation{Mistral AI}

\date{\today}

\begin{abstract}
\noindent We introduce a quasiparticle ansatz for Neural Quantum States that gives access to spectral functions of large two dimensional systems, constructed from a ground state expressed as a Vision Transformer with a String Bond State head. We show that by projecting the Hamiltonian onto the tangent space of a single tensor of the head of the ground state, we can compute energies and spectral weights for localized excitations from a linear eigenvalue problem. We validate the method by computing the Dynamical Structure Factor of the square lattice Heisenberg model up to $48\times48$ sites. We perform the same calculation for the triangular lattice on systems of up to $N=1728$ spins, and argue that the magnon at the $Y_1$ point lies above the continuum edge, suggesting its decay.
\end{abstract}

\maketitle

\prlsec{Introduction}
The computation of dynamical correlation functions is a central challenge in quantum many-body physics, as it allows direct comparison with the spectral properties measured by experimental probes, such as inelastic neutron scattering. While these quantities can be computed at high temperature with quantum Monte Carlo methods, reaching low temperatures is hampered by ill-conditioned analytic continuation~\cite{Jarrell1996,Sandvik1998}, frustration and the sign problem. 
Matrix Product State (MPS) methods have enabled accurate calculations of dynamical observables via real time evolution~\cite{White2004,Haegeman2016} or subspace methods~\cite{Holzner2011,Haegeman2012}, but remain hard to extend to higher dimensions.

Variational Monte Carlo (VMC) with Neural Quantum States (NQS)~\cite{Carleo2017} is an accurate tool for computing static ground state properties of 2D quantum systems~\cite{Chen2024,Nutakki20263D,Rigo2026Review} but the extension to dynamical properties struggles to provide reliable results. 
These rely either on the direct real time evolution of a perturbed wavefunction~\cite{Carleo2017tVMC,Schmitt2020dynamics,MendesSantos2023,sinibaldi_unbiasing_2023,gravina_neural_2024,kahn_variational_2025}, or on the computation of frequency-dependent response functions by building a basis for the response dynamics~\cite{Hendry2019,parnes_nuclear_2025,Rigo2025Lanczos,Chen2025Ghost,Mahajan2024,Zhang2026NeuralPolaron}.
While those methods theoretically circumvent the expressivity limits of MPS, they require solving nonlinear and noisy~\cite{misery_looking_2026} variational problems along time or at each frequency, which remains challenging, is computationally expensive and makes the tools hard to use in practice. 

We tackle this challenge by exploiting a particular \textit{physical bias} in the construction of NQS. 
The success of NQS is partly due to biases that account for physical features such as fermionic antisymmetry~\cite{Denis2025Comment}, lattice symmetries~\cite{Nutakki2025,Sharma2026Comparing} or locality of correlations~\cite{Viteritti26Thermodynamic}, enforced via physically motivated layers. While this physical bias is nowadays understood as a central ingredient needed to converge accurate ground-state wavefunctions, we currently lack a systematic way to inject a \textit{dynamical} physical bias into a variational NQS calculation.

To this end, we draw inspiration from \textit{quasiparticle tangent-space} methods for Tensor Networks~\cite{Pirvu2012,Haegeman2012,Vanderstraeten2019PEPS,Vanderstraeten2019}.
Those methods forego an expensive time evolution of a locally perturbed state in the full variational space (akin to what TEBD~\cite{Vidal2004} and TDVP~\cite{Haegeman2016} perform) and instead restrict the dynamics to a manifold where the local perturbation of the ground-state maintains a $\kvec$-momentum quasiparticle structure.
This leads to remarkable simplifications of the dynamical equations which allow for computing spectral quantities within the manifold at a reduced cost.

In this Letter we introduce an efficient NQS algorithm for the computation of excited states and spectral quantities of high dimensional systems. 
This is based on a new architecture that hybridizes the capabilities of NQS to express ground state correlation with the physical prior given by a tensor network head.
To extend the quasiparticle approach to NQS, we perform \textit{head surgery} on the translational invariant vision encoder~\cite{Viteritti2023}, replacing its standard nonlinear last layer with a locality-preserving String Bond State (SBS) head. 
To show the quality of our architecture and algorithm, we compute the Dynamical Structure Factor (DSF) of the square lattice Heisenberg model, a regime where unbiased QMC results are available~\cite{Shao2017}, for sizes up to $48\times48$. 
As a more concrete example, we compute the DSF of the triangular-lattice Heisenberg antiferromagnet on systems of up to $N=1728$ spins on the torus. For this system, we argue that the previously hypothesized magnon at the $Y_1$ point in the Brillouin zone is not stable to decay in the continuum of scattering states~\cite{Capriotti1999,Zheng2006,Chernyshev2009,Verresen2019,Ito2017,Macdougal2020}.

\begin{figure}[t]
\includegraphics[width=\columnwidth]{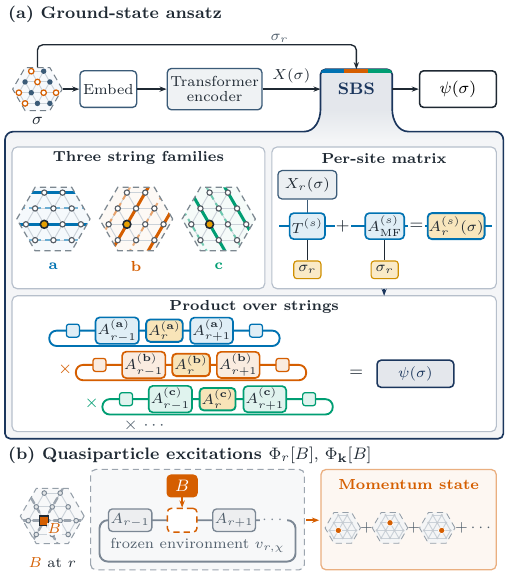}
\caption{The architecture used in this work. a) The ground state ansatz maps a configuration to features via a linear embedding, after which correlations are encoded by transformer layers. The amplitude $\psi_0(\sigma)$ is then computed by indexing the SBS head.  b) The variational states $\Phi_\rvec[B](\sigma)$ representing local excitations are defined as a frozen environment contracted with variational tensors $B$.}
\label{fig:ansatz}

\end{figure}

\prlsec{Backflow-SBS ground-state ansatz}%
We consider a system of $N$ $d$-dimensional degrees of freedom, expressed on a basis of configurations
$\sigma=(\sigma_1,\dots,\sigma_N)$, and define a variational state parametrized by a \textit{backflow String Bond State} (SBS)~\cite{Schuch2008,Sfondrini2010,Fan2026}:
\begin{align}
\psig(\sigma)&=\prod_{s}\Tr\Big[\prod_{\rvec\in s}A^{(s)\sigma_{\rvec}}_{\rvec}(\sigma)\Big].
\label{eq:gs}
\end{align}
The ansatz is a product of several periodic MPS called \textit{strings}: each $A^{(s)\sigma_r}_{\rvec}(\sigma)$ is the $D\times D$ matrix defining the MPS along string $s$, where $D$ is the \textit{bond dimension}, and $\sigma_{\rvec}$ is the value of configuration $\sigma$ at position $\rvec$. 
The amplitudes $\psi_0(\sigma)$ are then constructed by multiplying the traces of $n_s$ strings. The set of strings can be arbitrarily chosen over all the possible coverings of the physical lattice, such that for each lattice position $\rvec$ there is at least one string defined on the site. 
Here, we restrict to the simplest case of strings following the directions $\mathbf{\delta}_a$ of the bonds of the physical lattice. A sketch of the strings corresponding to a triangular lattice is represented in Fig.~\ref{fig:ansatz}(a). While this ansatz is less expressive than Projected Entangled Pair States (PEPS), containing only $O(dn_sD^2)$ parameters compared to $O(dD^4)$, it can be exactly contracted in polynomial time, allowing us to scale to larger system sizes. 

To introduce non local correlations that are not captured by bare SBS, we introduce a backflow correction dependent on the whole $\sigma$:
\begin{align}
A^{(s)\sigma_{\rvec}}_{\rvec}(\sigma)&=A^{(s)\sigma_{\rvec}}_{\mathrm{MF},\rvec}+\sum_{f=1}^{F}X_{\rvec}(\sigma)_f\,T^{(s)\sigma_{\rvec}}_{f,{\rvec}},
\label{eq:A}
\end{align}
where the $A_{\mathrm{MF}}$ are the configuration independent matrices that would define a normal SBS. The backflow transformation is enforced by a string dependent tensor $T^{(s)\sigma_r}_{f,\rvec}$, multiplied by a vector $X_{\rvec}(\sigma)_f$ dependent on the full configuration. 
The equivariant features $X_{\rvec}(\sigma)$ come from a Neural Network Encoder, that we choose to be an equivariant Vision Transformer with factored and spatial attention~\cite{Rende2024FactoredAttention,Viteritti26Thermodynamic}. The model dimension (or number of features) of the encoder is $F$. This choice allows us to construct an ansatz respecting the translational symmetries of the lattice, by imposing $T^{(s)\sigma_{\rvec}}_{f,{\rvec}} = T^{(s)\sigma_{\rvec}}_{f}$. The ansatz is sketched in Fig.~\ref{fig:ansatz}(a). For details on the architecture, see \cite{supp}. 
We remark that this ansatz can capture long range correlations, while keeping the local structure typical of tensor networks in the last layer. 

To obtain the ground state we optimize the ansatz in Eq.~\eqref{eq:gs} via VMC, minimizing the energy using Stochastic Reconfiguration~\cite{Sorella1998,Chen2024,Rende2024} with SPRING~\cite{Goldshlager2024SPRING}. 
To bias the ansatz toward a given symmetry sector of the Hamiltonian, while also reducing the variance of the optimized state, we average the amplitudes over the symmetry group.

\prlsec{Quasiparticle ansatz for NQS}
The multilinear nature of the last layer of our ansatz makes it possible to build a basis for localized excitations modifying a minimal number of parameters. 
This is similar to a layer-wise restriction of the variational tangent space, which has been proven beneficial in the context of ground-state optimization~\cite{Shokry2025BlockSR}.
This approach generalizes the single mode approximation introduced by Feynman~\cite{Feynman1954} drawing on the Tensor Networks quasiparticle ansatz~\cite{Pirvu2012,Haegeman2012,Vanderstraeten2019}, where localized excitations are modeled as vectors in the tangent space of the ground state.

From the optimized ground state $\psi_0$, we construct localized variational states at $\rvec$ as
\begin{equation}
\Phi_{\rvec}[B](\sigma) = B_{\chi,\rvec}\,\frac{\partial{\psi_0(\sigma)}}{\partial T_{\chi,\rvec}} = \psi_0(\sigma)\,B_{\chi,\rvec}\,v_{\rvec,\chi}(\sigma).
\label{eq:tangent-local}
\end{equation}
Here $\chi=(a,p,f,\alpha,\beta)$ is a collective index including the string family $a$, the physical index $p$, the feature channel $f$ (including the mean-field term) and the bond indices $\alpha,\beta$, while $v_{\rvec,\chi}(\sigma)$ is the \textit{environment} of the tensors $B_{\rvec}$, normalized as $v_{\rvec,\chi}=\partial\log\psi_0/\partial T_{\chi,\rvec}$. For a translationally invariant state, where $T_{\chi,\rvec} \equiv T_{\chi}$, the variational space is defined by a single matrix $B_{\chi,\rvec} \equiv B_{\chi}$. This construction generalizes easily to ground states with a larger unit cell, where a different $B$ has to be inserted for each $\rvec$ inside the cell. 

We then construct a basis at fixed momentum $\kvec$:
\begin{equation}
\Phi_{\kvec}[B](\sigma) = \sum_{\rvec} e^{-i\kvec\cdot\rvec}\Phi_{\rvec}[B](\sigma) = \psi_0(\sigma)\,B_{\chi}\,u_{\kvec,\chi}(\sigma),
\label{eq:qp}
\end{equation}
where we define the Fourier transformed environment $u_{\kvec,\chi}(\sigma)=\sum_{\rvec}e^{-i\kvec\cdot\rvec}v_{\rvec,\chi}(\sigma)$. For each $\kvec$, we obtain the energies $E_{\kvec}$ of single particle excitations by choosing the $B$ that makes the Rayleigh-Ritz quotient stationary
\begin{equation}
    E_{\kvec}[B] = \frac{B_I^* H_{\kvec,IJ} B_J}{B_I^* N_{\kvec,IJ} B_J},
\end{equation}
where the projected Hamiltonian $\Hk$ and the effective norm $\Nk$ are defined as

\begin{align}
    B_I^* N_{\kvec,IJ} B_J = \sum_{\sigma} |\Pi\Phi_{\kvec}[B](\sigma)|^2, \\
    B_I^* H_{\kvec,IJ} B_J = \sum_{\sigma,\sigma'} [\Pi\Phi_{\kvec}[B](\sigma')]^*H_{\sigma'\sigma}\Pi\Phi_{\kvec}[B](\sigma),
\end{align}
with $\Pi= 1-\ket{\psi_0}\bra{\psi_0}/\braket{\psi_0}{\psi_0}$ the projector on the subspace orthogonal to the ground state. 

This is equivalent to solving the generalized eigenvalue problem
\begin{equation}
\Hk B=E_{\kvec}\,\Nk B,
\label{eq:gevp}
\end{equation}
where the matrices have dimension $M\times M$ with $M=O(d\,n_a(F+1)D^2)$ and $n_a$ the number of string families. For the systems considered in this work $M\lesssim3\times10^4$, making the solution of the problem in Eq.~\eqref{eq:gevp} obtainable via linear algebra routines.

As the explicit construction of the matrices $\Hk$ and $\Nk$ would require the evaluation of the network on all the exponentially many configurations $\sigma$ and $\sigma'$, we estimate them using samples $\sigma$ drawn from the ground state probability distribution $p\propto |\psig(\sigma)|^2$ as

\begin{align}
(\Nk)_{IJ}&=\mathbb{E}_{\sigma\sim p}[\Delta u^{*}_{\kvec,I}(\sigma)\,\Delta u_{\kvec,J}(\sigma)],
\label{eq:Nk}\\
(\Hk)_{IJ}&=\mathbb{E}_{\sigma\sim p}\left[\Delta u^{*}_{\kvec,I}(\sigma)(H\Delta u)_{\kvec,J}(\sigma)\right].
\label{eq:Hk}
\end{align}
Here $\Delta u_{\kvec}=u_{\kvec}-\mathbb{E}_{\sigma\sim p}[u_{\kvec}]$ are \textit{centered} environments while $(H\Delta u)_{\kvec,J}$ represents the action of the Hamiltonian on the environments.

\begin{equation}
(H\Delta u)_{\kvec,J}(\sigma)=\sum_{\sigma'}H_{\sigma\sigma'}
\frac{\psig(\sigma')}{\psig(\sigma)}\,\Delta u_{\kvec,J}(\sigma').
\end{equation}
The centering enforces the projection $\Pi$ on the subspace orthogonal to $\psi_0$, while lowering the variance of the estimator~\cite{Nightingale2001,Toulouse2007}. The estimation of the matrices then reduces to the computation of the environments $u_{\kvec}$ and the terms $(H\Delta u)_\kvec$. With a translation-equivariant encoder, all the $u_\kvec(\sigma)$ for every $\kvec$ are computed with a single forward pass of the NQS. This, together with the fact that estimation requires only the accumulation of the vectors $u_{\kvec}(\sigma)$ of dimension $M$ instead of the full matrices of dimension $M^2$, drastically reduces the GPU time and memory consumption. Details on the construction of the estimators in Eq.~\eqref{eq:Hk} and on the estimation procedure can be found in Ref.~\cite{supp}.

Once $N_{\kvec}$ and $H_{\kvec}$ are obtained, we reconstruct the energies and the optimized $B$ by solving the GEVP in Eq.~\eqref{eq:gevp}. This requires the inversion of the Gram matrix $N_\kvec$, that is not full rank due to the invariance of the state under the gauge transformation $B^{(a)}_{f} \rightarrow B^{(a)}_{f} + Y^{(a)} T^{(a)}_{f} - e^{-i\kvec\cdot\boldsymbol{\delta}_a} T^{(a)}_{f} Y^{(a)}$, with $T^{(a)}_f$ the ground-state tensors of family $a$, for a generic $D\times D$ matrix $Y^{(a)}$ per family. We explicitly remove these zero modes and then solve the GEVP using a QR transformation, which reduces both statistical and floating point noise and allows us to keep the full rank of $\Nk$~\cite{Drmac2018,Demmel2012}.

\begin{figure}[t]
    \centering
    \includegraphics[width=\columnwidth]{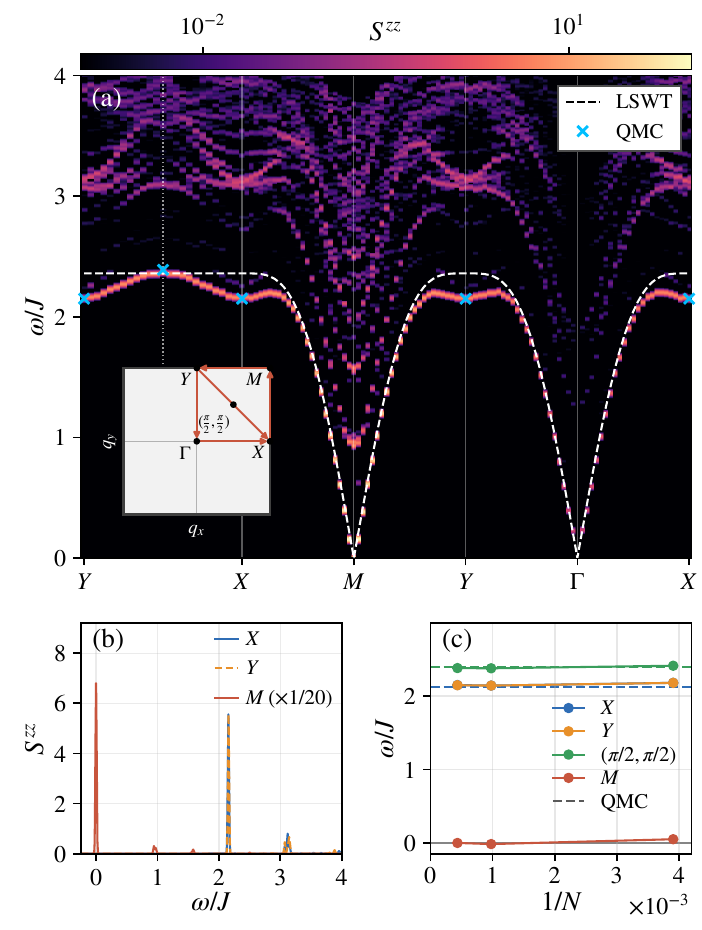}
    \caption{DSF for the square lattice Heisenberg model. a) Longitudinal DSF of the $48\times 48 $ lattice along a chosen path across the Brillouin zone indicated in the inset. The dispersion is strongly renormalized at the $X$ and $Y$ points compared to LSWT predictions, in accordance with QMC results. b) The weight at the $M$, $Y$ and $X$ points. The residue at $X$ and $Y$ is the same, as required by the $C_4$ lattice symmetry. c) Scaling of the DSF with the size of the system. The DSF reproduces the QMC results already for the $32\times32$ lattice.}
    \label{fig_square_dsf}
\end{figure}

\begin{figure*}[t]
\includegraphics[width=\linewidth]{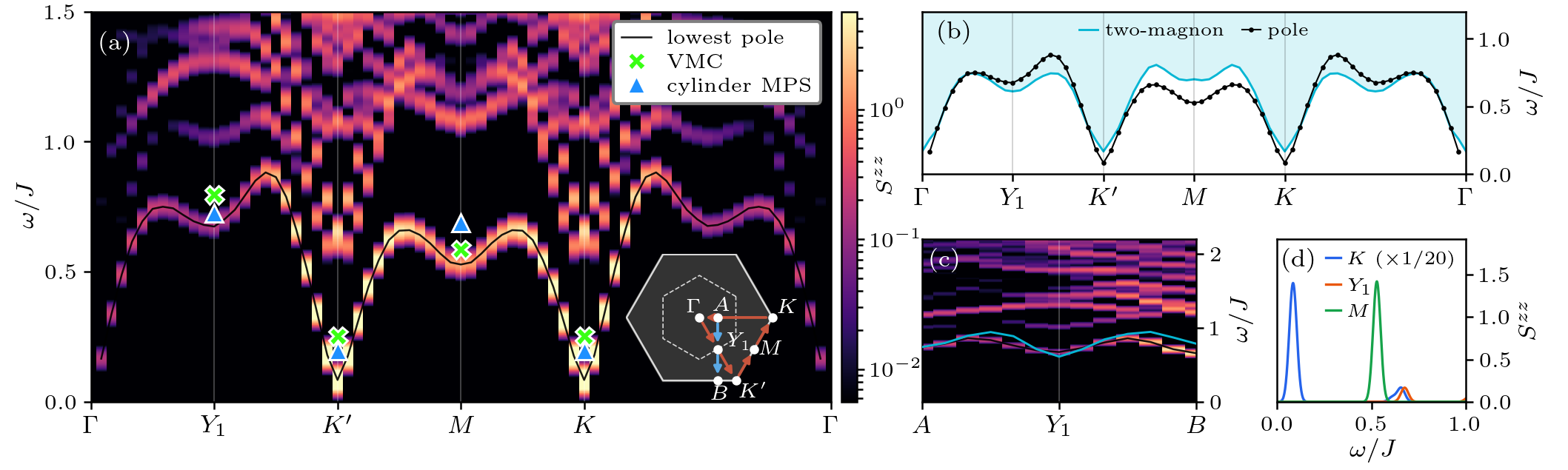}
\caption{Dynamical Structure Factor of the triangular Heisenberg model, with a Gaussian broadening $\sigma_g = 0.02$. a) DSF across a path in the Brillouin zone indicated by the inset. The NQS results show a roton dip at the $Y_1$ and $M$ points, with energies lower than VMC and MPS results. b) Lowest pole and two-magnon edge $\omega^{\rm 2m}_\kvec = \min_{\qvec}[\omega_{\qvec} + \omega_{\kvec-\qvec}]$ from the computed poles (an upper bound on the true edge): near $Y_1$ the pole lies above it. c) The DSF over the $A-B$ path in the Brillouin zone: the magnon lies over the continuum line at the $Y_1$ point. d) Line cut of the weights at the $K$, $M$, and $Y_1$ points showing the quasiparticle weight.}
\label{fig:tri_dsf}
\end{figure*}
\prlsec{Dynamical structure factor}The quasiparticle weights of the poles of Eq.~\eqref{eq:gevp} can be computed analogously to $\Nk$ and $\Hk$. For a local operator $O_{\rvec}$ and
$O_{\kvec}=N^{-1/2}\sum_{\rvec}e^{-i\kvec\cdot\rvec}O_{\rvec}$, the Lehmann representation of the DSF, projected on the basis of Eq.~\eqref{eq:qp}, gives
\begin{equation}
S(\kvec,\omega)=\sum_{n}\big|V_{n\kvec}^{\dagger}o_{\kvec}\big|^{2}\,
\delta\big(\omega-E_{n\kvec}\big),
\label{eq:dsf}
\end{equation}
where $E_{n\kvec}$ are the excitation energies obtained by solving Eq.~\eqref{eq:gevp}, and $V_{n\kvec}$ the corresponding eigenvectors, normalized as
$V_{n\kvec}^{\dagger}N_{\kvec}V_{m\kvec}=\delta_{nm}$, and
\begin{equation}
(o_{\kvec})_I=\mathbb{E}_{\sigma\sim p}\left[\Delta u^{*}_{\kvec,I}(\sigma)\,
\sum_{\sigma'}(O_{\kvec})_{\sigma\sigma'}
\frac{\psig(\sigma')}{\psig(\sigma)}
\right].
\label{eq:source}
\end{equation}
The quantity $o_\kvec$ can be estimated from the same centered environments accumulated to obtain $\Nk$ and $\Hk$. For visualization purposes, in the following we convolve the $\delta\big(\omega-E_{n\kvec}\big)$ with a Gaussian broadening with standard deviation $\sigma_g = 0.02$.

\prlsec{Square lattice Heisenberg model}%
To validate the algorithm, we compute the longitudinal DSF, corresponding to $O_\rvec = S^z_\rvec$, of the spin-$1/2$ antiferromagnetic Heisenberg model on the square lattice:
\begin{equation}
H=J\sum_{\langle ij\rangle}\mathbf{S}_i\cdot\mathbf{S}_j,
\label{eq:model}
\end{equation}
with $J>0$. This model presents a gapless mode at the ordering vector $M=(\pi,\pi)$ of the Brillouin zone, and roton-like minima at the $X=(\pi,0)$ and $Y=(0,\pi)$ points, in strong disagreement with semiclassical Linear Spin Wave Theory (LSWT) predictions. The presence of these minima has been confirmed by several methods~\cite{Zheng2005,Powalski2015,Christensen2007,DallaPiazza2015}, with the most accurate predictions obtained by Quantum Monte Carlo calculations for sizes up to $48\times 48$~\cite{Sandvik2001,Shao2017}. For our ansatz, the bipartition of the lattice allows us to perform a local Marshall transformation~\cite{Marshall1955} making the wavefunction amplitudes strictly positive.
In this way, we are able to reach ground states with a variance of order $10^{-4}$, on the same lattice sizes reachable by QMC. In Fig.~\ref{fig_square_dsf}(a), we reconstruct the gapless magnon at the $M$ point, and find a clear roton dip at the $X$ and $Y$ points as expected. The quasiparticle weight at these two points is equal, $S^{zz}\approx 0.72$, as required by the $C_4$ lattice symmetry, as shown in the line cut plot in Fig.~\ref{fig_square_dsf}(b). In Fig.~\ref{fig_square_dsf}(c) we show the scaling of the position of the poles with the system size. Already for a $32\times 32$ system the results are compatible with QMC ones within the error bar, confirming the reach of our algorithm.

\begin{figure}[t]
\includegraphics[width=\columnwidth]{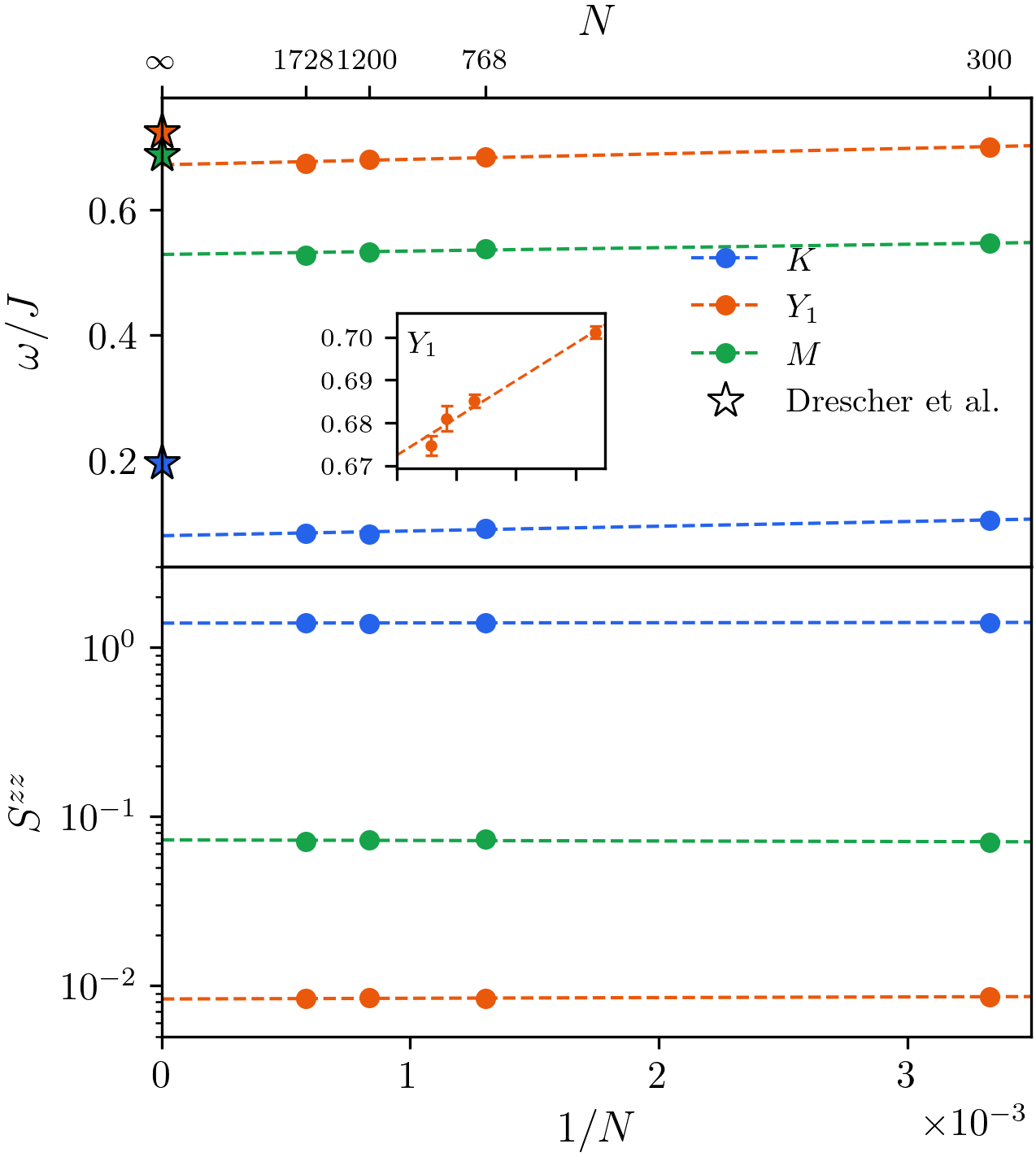}
\caption{Scaling of the lowest pole position and quasiparticle weight with system size at the $K$, $M$ and $Y_1$ points in the Brillouin zone, compared with the results in Ref.~\cite{Drescher2023}. All the quantities are computed using $196$k samples. The error bar is hidden by the marker. Inset: zoom on the scaling for the $Y_1$ point, showing the magnitude of the statistical error.}
\label{fig:scaling}
\end{figure}

\prlsec{Triangular lattice Heisenberg model}%
The case of the triangular lattice is more complex, as the frustrated interactions make the sign structure of the ground state non trivial, and the imposition of a local Marshall rule is impossible, as the lattice is not bipartite. Here, we are able to compute ground states for system sizes up to $N=1728$, with convergence comparable to state of the art calculations~\cite{Viteritti26Thermodynamic,supp}. The properties of the DSF of this model are still debated~\cite{Ferrari2019,Drescher2023,Kovalska2026}. Here, the presence of a roton dip at the $Y_1$ point of the Brillouin zone, corresponding to the edge of the magnetic Brillouin zone defined by the $120^\circ$ order, has been predicted by several methods~\cite{Verresen2019,Ferrari2019,Drescher2023,Macdougal2020}, but its exact nature is still debated. In particular, it is not clear whether the excitation is a stable isolated magnon, or if it decays in the continuum of scattering states~\cite{Chernyshev2006,Chernyshev2009,Zhitomirsky2013,Verresen2019}. We compute the out-of-plane DSF, $O_\rvec=S^z_\rvec$, using tori of $N=3L^2$ sites, with $L$ up to 24. The results are shown in Fig.~\ref{fig:tri_dsf}, with comparisons with established VMC results on the torus~\cite{Ferrari2019}, and MPS results on the cylinder~\cite{Drescher2023}. We find an isolated magnon at the $M$ point as expected. On the other hand, the magnon at $Y_1$ falls in the decay zone, as shown both in the path in Fig.~\ref{fig:tri_dsf}(b), and in the $A-B$ path in Fig.~\ref{fig:tri_dsf}(c). This is due to the fact that, in our calculations, $\omega_{Y_1}>\omega_K+\omega_M$, the kinematic continuum edge. The scaling of the magnon energies and weights at the $M$, $Y_1$, and $K$ points is shown in Fig.~\ref{fig:scaling}, confirming the stability and convergence of the DSF algorithm in the thermodynamic limit.

\prlsec{Conclusions}%
We introduced a flexible and efficient algorithm to compute the spectral properties of localized excitations on top of large scale NQS ground states. For paradigmatic spin models, our method is able to reproduce results in regimes where QMC predictions are available, and reaches larger sizes than other variational methods on systems with frustration, suggesting a different physics for the magnons of the triangular Heisenberg model. As our ansatz targets localized excitations, the decay of magnons can only be inferred kinematically: a future extension of the ansatz will comprise multiple interacting localized excitations~\cite{Vanderstraeten2014Smatrix,Vanderstraeten2015Scattering}, that can be used to study how the presence of interactions changes this picture. In general, our ansatz opens the possibility of creating interacting wavepackets that can be used to investigate scattering properties in two dimensional systems~\cite{Milsted2022Bubble,VanDamme2021Scattering,Pavesic2025Scattering}. These results pave the way to the efficient study of spectral quantities in systems where NQS reach the highest ground state accuracy. In particular, the method can be easily extended to obtain the spectral functions of two dimensional fermionic systems, where accurate NQS ans\"atze employing Tensor Network heads are available~\cite{Du2026,Chen2026Stripes,Chi2026NeuralGaussian}. Finally, the reach of NQS to Hamiltonians with long range couplings can be used in the benchmarking of recent quantum simulation experiments targeting spectral properties of these systems~\cite{Martin2026Spectral}.

\prlsec{Computational cost}%
The ground-state search for the $L=24$ triangular lattice calculation consumed about 900 GPU-hours on $16\times\text{H}200$.
The DSF procedure took around 200 H100 GPU-hours for the full path in Fig.~\ref{fig:tri_dsf}(a) using $65$k samples.

\begin{acknowledgments}
\prlsec{Acknowledgements}We acknowledge useful discussions with A. Shokry, A. Georges, R. Rende, Y. Wu, F. Becca, and S. Capponi.
Simulations were performed with NetKet~\cite{Vicentini2022,carleo_netket_2019}.
This software is built on top of JAX \cite{Jax2018Github}, equinox \cite{Kidger2021Equinox} and Flax \cite{Flax2020Github}.
F.V. and N.B. acknowledge support by the French Agence Nationale de la Recherche through the AICQM project, grant ANR-26-TSIA-0003.
This project was provided with computing HPC and storage resources by GENCI at IDRIS thanks to the grant 2026-A0200515698 on the supercomputer Jean Zay's H100 partition.
We acknowledge EuroHPC Joint Undertaking for awarding us access to Leonardo hosted by CINECA, Italy under grant EHPC-AIF-2026SC01-029.
This project was made possible thanks to compute and AI resources made available by Mistral.

\end{acknowledgments}

\textit{Data availability.} We will make the code used to run the simulations in this manuscript as well as the data of the trained models available in a later revision.

\bibliography{references}

\makeatletter %
\let\orig@hangfrom@section\@hangfrom@section
\let\orig@sectioncntformat\@sectioncntformat
\makeatother
\appendix
\setcounter{secnumdepth}{1}  %
\section*{End Matter}

\subsection{Ground-state properties}

For completeness, we report in Table~\ref{tab:results} the numerical values for several observables computed on the ground state. 
As discussed in Ref.~\cite{supp}, the states are trained without any symmetry beyond the innate translation-invariance, and we apply rotation and spin-flip projections when evaluating observables.
We report energy per site $E/N$, variance per site $\sigma^2/N$ and V-score~\cite{Wu2024Varbenc}.
We also report total spin $\langle S^2\rangle=C(\mathbf{0})$ and sublattice magnetisation $m=\sqrt{2C(\mathbf K)}/N$, where $C(\mathbf q)=\sum_{ij}e^{i\mathbf q\cdot(\mathbf r_i-\mathbf r_j)}\langle\mathbf S_i\cdot\mathbf S_j\rangle$.

\begin{table}[!h]
\footnotesize
\setlength{\tabcolsep}{1.5pt}
\begin{tabular*}{\columnwidth}{@{\extracolsep{\fill}}rrlrrrr@{}}
\toprule
$L$ & $N$ &  \multicolumn{1}{c}{$E/N$} & $\sigma^2/N$ & $V$ & \multicolumn{1}{c}{$\langle S^2\rangle$} &
 \multicolumn{1}{c}{$m$} \\
 & & & $\times10^{4}$ & $\times10^{3}$ & & \\
\midrule
10 & 300 & $-0.5516909$ & 6.53 & 2.14 & 2.95 & 0.28749 \\
16 & 768 & $-0.5515531$ & 6.25 & 2.05 & 7.62 & 0.26071 \\
20 & 1200 & $-0.5515283$ & 6.40 & 2.10 & 11.67 & 0.25341 \\
24 & 1728 & $-0.5515250$ & 6.39 & 2.10 & 16.78 & 0.24889 \\
\midrule
$\infty$ & $\infty$ & $-0.55153(1)$ & -- & -- & -- & $0.23(1)$ \\
\bottomrule
\end{tabular*}
\caption{\label{tab:results}Ground-state observables computed with $N_s=131\,072$ samples on all observables, except for the total spin $\langle S^2\rangle$ which used $N_s=16\,384$. Statistical errors, when not shown, are less than the least significant digit reported. }
\end{table}

\subsection{Extension to non-diagonal observables}

\noindent The approach described in the main text can be easily generalized to the computation of spectral properties of observables that are not diagonal in the computational basis. In this scenario, the excitation connects the ground state symmetry sector with a different sector. As in our ansatz the environments $\Delta u_{\kvec}$ are defined \textit{only} in terms of ground state amplitudes and configurations, the change of symmetry sector enters the ansatz via the tensor $B$. This can be modeled by factoring out a \textit{structure matrix} $R$ describing the off-diagonal action of the excitation, which connects a configuration $\tilde\sigma$ of the excited sector to the ground state configuration $\sigma^{(\rvec)}$ that differs from $\tilde\sigma$ only at site $\rvec$:

\begin{equation}
\begin{aligned}
    \Phi_{\rvec}[B](\tilde\sigma) &= \psi_0\big(\sigma^{(\rvec)}\big)\,B_{\chi,p}\,v_{\rvec}\big(\sigma^{(\rvec)}\big)[\chi,p],\\
    v_{\rvec}(\sigma)[\chi,p] &= R_{p\,\sigma_{\rvec}}\,\frac{\partial\log\psi_0(\sigma)}{\partial T_{\chi,\rvec}},
\end{aligned}
\end{equation}
where, as in Ref.~\cite{supp}, the physical index $p$ of $B$ is separated from the collective index $\chi$, and repeated indices are summed. In this way, the environments are only evaluated on configurations of the ground state sector. However, the momentum state $\Phi_{\kvec}[B](\tilde\sigma)=\sum_{\rvec}e^{-i\kvec\cdot\rvec}\,\Phi_{\rvec}[B](\tilde\sigma)$ involves a different configuration $\sigma^{(\rvec)}$ for each $\rvec$, so that $\psi_0$ no longer factors out as in Eq.~\eqref{eq:qp}. This in general costs $O(N)$ additional forward passes per sample.

\begin{figure}
    \centering
    \includegraphics[width=\linewidth]{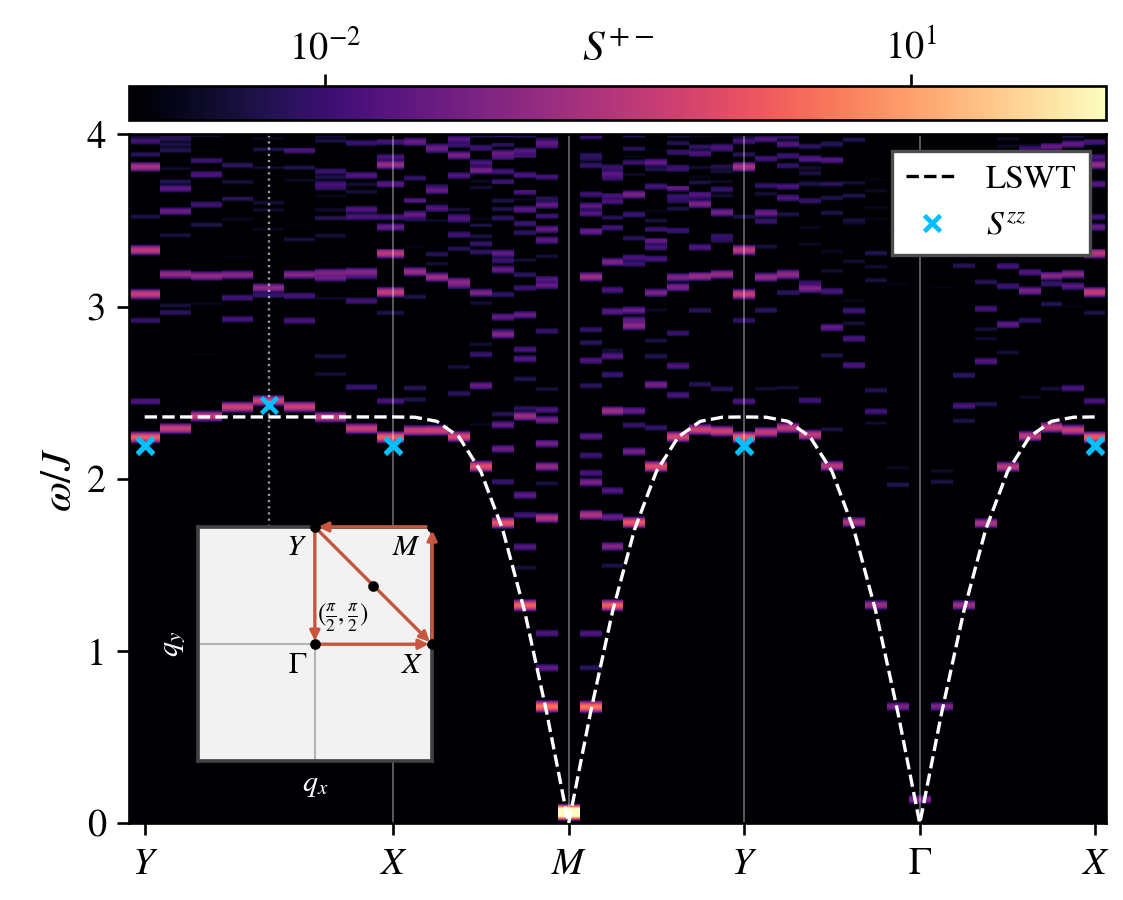}
    \caption{Transverse dynamical structure factor $S^{+-}$ for the $16\times16$ square lattice Heisenberg model. The pole position is compared to the one of the $S^{zz}$ computed on the same state at the same number of samples.}
    \label{fig:transverse}
\end{figure}

We apply this scheme to the square lattice Heisenberg model at size $16\times16$ to compute the transverse dynamical structure factor, where $O_\rvec = S^+_\rvec$. In this case, the excitation raises a spin at the position $\rvec$, and we directly set $R=S^+$. As in about half of the cases the $S^+$ annihilates the input configuration, the computation of this quantity is feasible despite the $O(N)$ scaling. The results are shown in Fig.~\ref{fig:transverse}. Here, the DSF $S^{+-}$ is comparable to the longitudinal $S^{zz}$ at the same size, with the poles lying $0.03$--$0.06\,J$ above the $S^{zz}$ ones, a residual violation of the $SU(2)$ symmetry by the variational ansatz.

\begin{figure}
    \centering
    \includegraphics[width=0.9\linewidth]{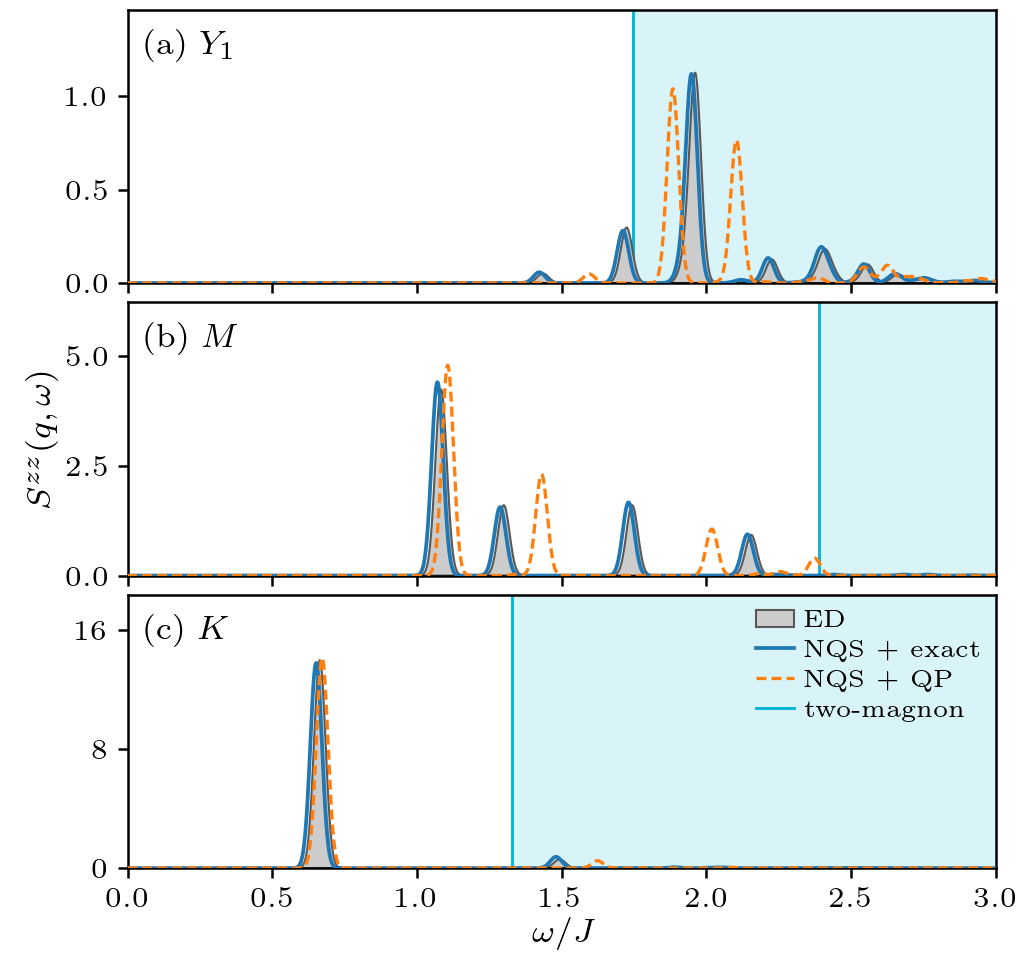}
    \caption{Line cuts for the $4\times6$ triangular ribbon. a) The $Y_1$ point lies inside the two-magnon continuum for this size, and our ansatz cannot capture its weight correctly. b) The magnon at point $M$ is well captured. c) The magnon at point $K$ is captured almost exactly.}
    \label{fig:exact}
\end{figure}

\subsection{Comparison with exact results}

\noindent For small system sizes, we can benchmark our algorithm against exact diagonalisation and disentangle the errors arising from the variational approximation of the ground state from those introduced by the tangent-space quasiparticle ansatz.
We therefore compute the DSF using a Lanczos expansion in the full  Hilbert space, starting from both the exact and the variational  ground states, and compare the results with those obtained using  our quasiparticle ansatz.

In Fig.~\ref{fig:exact}, we report this comparison for a $4\times6$ ribbon of the triangular lattice with $N=24$ spins.
The DSF reconstructed from the variational ground state (blue line)  is virtually indistinguishable from the exact result (gray), demonstrating the high accuracy of the underlying ground-state wavefunction.
The quasiparticle ansatz (orange line), instead, slightly overestimates the energy of the dominant excitations at the $M$ and $K$ points, while exhibiting more substantial deviations at the $Y_1$ point, both in the position and in the spectral weight of the poles.
This shows that the discrepancy can be attributed primarily to the restriction of the excitation manifold.

The reduced accuracy at the $Y_1$ point is consistent with the physical picture discussed in the main text: the dominant spectral features lie within the kinematically determined two-magnon continuum, where the hybridisation between single- and multi-particle excitations is expected to limit the accuracy of a single-quasiparticle ansatz.
Conversely, at the $M$ and $K$ points, the dominant excitations lie well below the continuum threshold, providing a physical justification for the success of the tangent-space approximation.

To conclude, we want to highlight an important feature of our approach: its variational character.
Thanks to the Rayleigh-Ritz principle, the eigenvalues of the Hamiltonian projected onto the quasiparticle tangent space provide upper bounds to the corresponding exact energies.
In theory this property does not extend to excitation energies, as these are obtained by subtracting a variational estimate of the ground-state energy.
However, thanks to the extreme accuracy of our ground states, the systematic error in the ground-state energy will be small compared to that of the excited states. 
An intuitive motivation can be the size of the variational space: while the ground-state search happens in a space with $\sim\!600$k parameters, the excited states lie in a variational manifold of $\sim\!30$k parameters.
Our estimates of the excitation energies can therefore be regarded, up to the ground-state energy error and statistical uncertainties, as variational upper bounds.
This is particularly evident at the $M$ and $K$ points, where the quasiparticle picture is well justified and the dominant excitations are accurately reproduced from above.

\clearpage
\onecolumngrid
\makeatletter
\@removefromreset{equation}{section}
\let\@hangfrom@section\orig@hangfrom@section
\let\@sectioncntformat\orig@sectioncntformat
\def\theequation@prefix{}
\makeatother
\setcounter{section}{0}\setcounter{subsection}{0}\setcounter{subsubsection}{0}
\setcounter{equation}{0}\setcounter{figure}{0}\setcounter{table}{0}
\renewcommand{\thesection}{\Roman{section}}
\renewcommand{\thesubsection}{\Alph{subsection}}
\renewcommand{\theequation}{S\arabic{equation}}
\renewcommand{\thefigure}{S\arabic{figure}}
\renewcommand{\thetable}{S\arabic{table}}
\renewcommand{\theHsection}{S\arabic{section}}
\renewcommand{\theHsubsection}{S\arabic{section}.\arabic{subsection}}
\renewcommand{\theHequation}{S\arabic{equation}}
\renewcommand{\theHfigure}{S\arabic{figure}}
\renewcommand{\theHtable}{S\arabic{table}}
\setcounter{secnumdepth}{2}

\begin{center}
{\large\bfseries Supplemental Material for ``Large scale spectroscopy of quantum matter with quasiparticle neural quantum states''}
\end{center}
\vspace{1em}

\section{Architecture details}

\noindent The variational wavefunction architecture used in this work is composed of a Vision Transformer (ViT) encoder followed by our own string bond state head. In our implementation, a physical configuration $\sigma = (\sigma_1,\ldots,\sigma_N)\in\{-1,+1\}^N$ of length $N$ is mapped into $N$ vectors (or tokens) of length $F$ by a linear transformation, $\sigma_i\mapsto\sigma_i\bm{w}_E+\bm{b}_E$ with $\bm{w}_E,\bm{b}_E\in\mathbb{R}^{F}$. 
After this \textit{embedding} step, the tokens are processed by $n_\ell$ residual attention layers, composed of a \textit{multi-head spatial factored attention} layer followed by a \textit{dense layer} with expansion factor $4$. 
We follow the prescriptions of Ref.~\cite{Viteritti26Thermodynamic} for the spatial attention layers, using a translationally-equivariant attention matrix $\alpha_{ij}\equiv K_{ij}\alpha(i-j)$, with $K_{ij}=e^{-\gamma_h d_{ij}}/\sum_{j'}e^{-\gamma_h d_{ij'}}$, with $d_{ij}$ the lattice distance between sites $i$ and $j$ on the torus and $\gamma_h>0$ a trainable parameter for each head and layer. 
Since $\alpha$ does not depend on the input, the attention acts on each feature channel as a cyclic convolution over the torus, which we evaluate via a Fast Fourier Transform, reducing its cost from $O(FN^2)$ to $O(FN\log N)$. For the largest simulations on the triangular lattice, we use $F=72$, a number of heads per layer $n_h = 12$, and $n_\ell=8$, for a total of $587\,040$ encoder parameters at $N=1728$. 

\begin{figure}[htb]
\includegraphics[width=\textwidth]{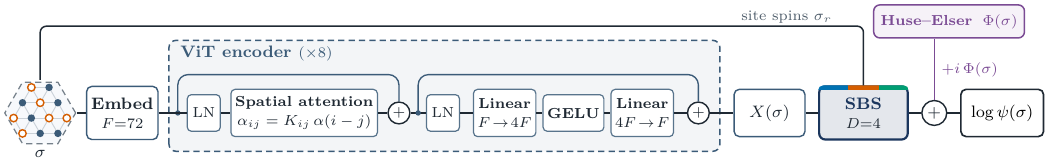}
\caption{\label{fig:arch}Architecture of the ground-state ansatz on the triangular lattice. LN is a LayerNorm layer. The thin lines ending on $\bigoplus$ represent residual connections.}
\end{figure}

Before being processed by the head, the vector outputs of the ViT encoder $\bm{x}_{\rvec}(\sigma)$ are normalized as $X_{\rvec}(\sigma) = (\bm\mu + \lambda\,\bm{x}_{\rvec}(\sigma))/\|\bm\mu + \lambda\,\bm{x}_{\rvec}(\sigma)\|$.
Those features are then contracted in parallel with the feature leg of the tensor $T^{(s)}_{f,{\rvec}}$ to construct the backflow transformation.
After summing the resulting three legged tensors with the mean field tensors $A^{(s)\sigma_{\rvec}}_{\mathrm{MF},\rvec}$, each physical leg of the resulting SBS is indexed with the values of the configuration $\sigma$. At this point, the log-amplitude is obtained by contracting each string of $D\times D$ matrices independently and summing the results,
\begin{equation}
\log\psi_{\rm SBS}(\sigma)=\sum_s\log\Tr\Big[\prod_{\rvec\in s}A^{(s)}_{\rvec}(\sigma)\Big].
\label{eq:logpsi_strings}
\end{equation}
The norm of the matrices $A^{(s)}_{\rvec}(\sigma)$ depends on the configuration through the features, so the product of the matrices of a string can easily over- or underflow. To avoid this, we normalize every partial product by its Frobenius norm and accumulate the logarithms of the norms separately. Writing each matrix as $A^{(s)}_{\rvec}=e^{\log\|A^{(s)}_{\rvec}\|_F}\,\hat A^{(s)}_{\rvec}$, with $\hat A^{(s)}_{\rvec}=A^{(s)}_{\rvec}/\|A^{(s)}_{\rvec}\|_F$, the trace of a string becomes
\begin{equation}
\log\Tr\Big[\prod_{\rvec\in s}A^{(s)}_{\rvec}(\sigma)\Big]=\sum_{\rvec\in s}\log\big\|A^{(s)}_{\rvec}(\sigma)\big\|_F+\log\Tr\Big[\prod_{\rvec\in s}\hat A^{(s)}_{\rvec}(\sigma)\Big],
\label{eq:peel}
\end{equation}
so that only unit-norm matrices are multiplied, while the log-norms are summed separately. 
As the sequential contraction of a string of length $L$ would require $O(L)$ consecutive matrix products, we rely instead on grouped contractions, where groups of two or more tensors are contracted in parallel, reducing the number of sequential steps to $O(\log L)$.
\section{Ground state and tangent space on the triangular lattice} %
\label{app:symmetry}
\noindent In this section, we give details on the optimization procedure to obtain the ground states on the triangular lattice. As the initialization of the SBS head strongly biases the initial state towards a ferromagnetic state, we introduce an external phase corresponding to the semi-classical Huse-Elser state~\cite{HuseElser1988}:
\begin{equation}
\psi(\sigma)=e^{i\Phi(\sigma)}\psi_{\rm SBS}(\sigma),\quad
\Phi(\sigma)=\frac{\pi}{3}\Big(\sum_{i\in B}\sigma_i-\sum_{i\in C}\sigma_i\Big)+\frac{\beta_{\rm H}}{8}\sum_{j}\sum_{m=0}^{5}(-1)^m\sigma_{j+\bm e_m}\sigma_j\sigma_{j+\bm e_{m+2}},
\label{eq:huse}
\end{equation}
with $B$, $C$ two of the three sublattices of the $120^\circ$ order, $\bm e_m$ the six bond vectors in angular order, $\sigma_i=\pm1$, and $\beta_{\rm H}$ a variational parameter initialized at $0.27$. As $\Phi$ does not depend on the head tensors, it does not enter $v_{\rvec}(\sigma)=\partial \log\psi_0(\sigma)/\partial T$. This phase is odd under the global spin flip $F$, and under the $60^\circ$ rotation $R$. It is then invariant under the action of $R\times K$ and $F\times K$, with $K$ the complex conjugation.

We train the network according to the schedules in Table~\ref{tab:stages}, initializing the network at each system size with the weights of the smaller one. To speed up the optimization, we do not enforce any further lattice symmetry during training. On the other hand, to evaluate the energies and the DSF, we use the projected wavefunction
\begin{equation}
\psi_0(\sigma)=\tfrac14\Big[\psi(\sigma)+\psi^*(R\sigma)+\psi^*(-\sigma)+\psi(-R\sigma)\Big],\label{eq:psiP}
\end{equation}
the product of the antiunitary projections $R\times K$ and $F\times K$. As $RK$ has order 6 and only two of its powers are summed, the state is projected onto $FK=+1$ and only approximately onto $RK=+1$, also fixing the unitary $RF=+1$. 
The excitation ansatz introduces an independent $B$ tensor in each term of Eq.~\eqref{eq:psiP}, $B=(B^{(0)},\dots,B^{(3)})$. This corresponds to a number of free parameters in the tangent space $M=4\,d\,n_a(F+1)D^2=28032$.

\begin{table}
\caption{\label{tab:stages} Training stages of the ground state of the triangular lattice Heisenberg model reported in the main text. Most sizes are trained with a multi stage recipe (A$\rightarrow$B), where each simulation is initialized starting from a previous one, as indicated by the arrows. All stages use SPRING (momentum 0.9) with $16384$ samples per iteration and one sweep. $\nearrow$ is a linear warm-up, $\searrow$ a cosine decay that reaches its final value at iteration $T$ of the stage. GPUs are NVIDIA H200.
}
\begin{center}
\def\wss#1{\makebox[0.75em]{#1}}%
\def\wsb{\wss{$\vert$}\hspace{-0.3em}$\rightarrow$\,}%
\def\wsl{\wss{\hspace{0.12em}\smash{\raisebox{0.28em}{$\lfloor$}}}\hspace{-0.3em}$\rightarrow$\,}%
\def\wsd{\wss{$\downarrow$}}%
\def\wsi{\hspace{1.35em}}%
\footnotesize
\begin{tabular}{@{}rl@{\hspace{1em}}r@{\hspace{1em}}cr@{\hspace{1.5em}}crrr@{}}
\toprule
 & & & \multicolumn{2}{c}{learning rate} & diag.\ shift & & & \\
\cmidrule(lr){4-5}\cmidrule(lr){6-6}
$L$ & stage & iterations & $\eta/10^{-4}$ & $T$ & $\lambda/10^{-4}$ & GPUs & s/it & GPU-h \\
\midrule
10 & \wss{A} & 1300 & $50\searrow10$ & 5000 & 1 & 8 & 43 & 124 \\ %
 & \wsb B & 400 & $10\searrow1$ & 400 & 3 & 16 & 16 & 29 \\ %
 & \wsd & & & & & & & \\
16 & \wss{A} & 400 & $3\nearrow10\searrow1$ & 600 & 3 & 16 & 97 & 173 \\ %
 & \wsb B & 200 & $1\nearrow4\searrow1$ & 200 & 3 & 8 & 200 & 89 \\ %
 & \wsd & & & & & & & \\
20 & \wss{A} & 300 & $1\nearrow4\searrow1$ & 400 & 3 & 16 & 237 & 316 \\ %
 & \wsl B & 100 & $1\nearrow1.5\searrow1$ & 100 & 3 & 16 & 261 & 117 \\ %
 & \wsi\wsd & & & & & & & \\
24 & \wsi\wss{A} & 400 & $1\nearrow4\searrow1$ & 400 & 3 & 16 & 508 & 920 \\ %
\bottomrule
\end{tabular}%
\end{center}
\end{table}

\section{Details on the quasiparticle ansatz}
\label{sec:bloch}

\noindent In this section, we derive the form of the estimators for the matrices $\Nk$ and $\Hk$ as defined in Eqs.~(6)--(7) of the main text, for excitations in both diagonal and off diagonal sectors. We consider a translationally invariant ground state $|\psi_0\rangle$, and a quasiparticle state $|\Phi_0[B]\rangle$ constructed by adding a variational tensor $B$ at a reference site. We can construct a momentum-resolved excitation ansatz as 

\begin{equation}
\ket{\Phi_\kvec[B]} \;=\; \sum_{\nvec} e^{-i\kvec\cdot\nvec}\,\mathcal{T}^{\nvec}\,\ket{\Phi_0[B]},
\label{eq:bloch}
\end{equation}
where $\kvec$ and $\nvec$ are vectors in reciprocal and direct space for the lattice of interest, and $\mathcal{T}^{\nvec}$ is a translation by $\nvec$, so that $\Phi_\kvec$ has the form of Eq.~(4) of the main text. For SBS, where the amplitude is a product of strings, the operator $\mathcal{T}^{\nvec}$ acts by shifting the tensors along a string if $\nvec$ is parallel to its direction, and by rigidly translating the strings of a family if $\nvec$ is not parallel to it. With our choice of uniform $T_{\chi}$ for each string family and an equivariant encoder, we have that $\mathcal{T}^{\nvec}|\psi_0\rangle = |\psi_0\rangle$ $\forall\, \nvec$. This can be extended for larger unit cells: in this case, for each site in the unit cell we have to define a different $B$ matrix.

The amplitude of the state $\ket{\Phi_\kvec[B]}$ on a configuration in the excited state symmetry sector $\tilde{\sigma}$ is 
\begin{equation}
    \braket{\tilde{\sigma}}{\Phi_\kvec[B]} = \Phi_\kvec[B](\tilde{\sigma}) =\sum_{\nvec} e^{-i\kvec\cdot\nvec}\, \braket{\mathcal{T}^{-\nvec}\tilde{\sigma}}{\Phi_0[B]},
\label{eq:parametrized_qp}
\end{equation}
where the amplitudes $\braket{\mathcal{T}^{-\nvec}\tilde{\sigma}}{\Phi_0[B]}$ can be written in terms of the environment $v_0$, evaluated on the ground state configuration $\sigma^{(\nvec)}$ that differs from $\tilde{\sigma}$ only at site $\nvec$, as
\begin{equation}
\langle \mathcal{T}^{-\nvec}\tilde{\sigma} | \Phi_0[B] \rangle \;=\; \psi_0\big(\mathcal{T}^{-\nvec}\sigma^{(\nvec)}\big)\,B_{\chi,p}\, v_0\big(\mathcal{T}^{-\nvec}\sigma^{(\nvec)}\big)[\chi,p], \qquad v_0(\sigma)[\chi,p] = R_{p\,\sigma_0}\,\frac{\partial \log \psi_0(\sigma)}{\partial {T_{\chi,\mathbf{0}}}},
\label{eq:linear}
\end{equation}
with repeated indices summed. 

If using an equivariant encoder and a translationally invariant ground state, such that $X_\rvec(\mathcal{T}^{-\nvec}\sigma) = X_{\rvec+\nvec}(\sigma)$ and $A_\rvec(\mathcal{T}^{-\nvec}\sigma) = A_{\rvec + \nvec}(\sigma)$, the amplitude reduces to $\psi_0(\mathcal{T}^{-\nvec}\sigma^{(\nvec)})=\psi_0(\sigma^{(\nvec)})$ and $v_0(\mathcal{T}^{-\nvec}\sigma^{(\nvec)})[\chi,p] = v_{\nvec}(\sigma^{(\nvec)})[\chi,p]$ with
\begin{equation}
v_{\rvec}(\sigma)[\chi,p]
=\frac{X_{\rvec}(\sigma)_f\,\big[E^{(s)}_{\rvec}(\sigma)\big]_{\beta\alpha}}
{\Tr\big[A^{(s)}_{\rvec}(\sigma)\,E^{(s)}_{\rvec}(\sigma)\big]}\,R_{p\,\sigma_{\rvec}},
\label{eq:v_explicit_2d}
\end{equation}
where $\chi=(a,f,\alpha,\beta)$ is the collective index gathering the string family, the features and the bond indices, and $E^{(s)}_{\rvec}$ is the contraction of all the tensors of the string $s$ of family $a$ passing through $\rvec$, except the one at position $\rvec$. Note that the computation of each $v_\rvec$ does not require the contraction of all strings, but only the ones that pass through $\rvec$. Moreover, as the $E^{(s)}_{\rvec}$ only differ from each other via the choice of the left-out tensor $A^{(s)}_{\rvec}$, only a single forward pass of the encoder per configuration $\sigma$ is needed to compute all of them.

The structure matrix $R$ models the effect of the excitation on the symmetry sector, connecting the configuration $\tilde{\sigma}$ of the excitation symmetry sector to a configuration $\sigma^{(\nvec)}$ in the ground state sector by modifying the local state at site $\nvec$. In this way, each amplitude $\langle \mathcal{T}^{-\nvec}\tilde{\sigma} | \Phi_0[B] \rangle $ is defined in terms of environments computed only on ground state configurations. This is fundamental, as the network is not trained to represent states outside the ground state symmetry sector. In general, $\tilde{\sigma}$ is connected to a different $\sigma^{(\nvec)}$ for each translation $\nvec$. In our examples, the $R$ matrices are $S^+$ or $S^-$, corresponding to raising or lowering of a spin to construct the transverse DSF. In case of an excitation diagonal in the computational basis, $R=\delta$ and $\sigma^{(\nvec)}=\tilde\sigma$ for every $\nvec$.

Substituting Eq.~\eqref{eq:linear} in Eq.~\eqref{eq:parametrized_qp}, we obtain for the ansatz state
\begin{equation}
\Phi_\kvec[B](\tilde\sigma)=\sum_{\nvec}e^{-i\kvec\cdot\nvec}\,\psi_0\big(\sigma^{(\nvec)}\big)\,B_{\chi,p}\,v_{\nvec}\big(\sigma^{(\nvec)}\big)[\chi,p].
\label{eq:qp_amplitude_sum}
\end{equation}
For $R=\delta$, $\sigma^{(\nvec)}=\tilde\sigma = \sigma$ for every $\nvec$, and the ground state amplitude factors out of the sum,
\begin{equation}
\Phi_\kvec[B](\sigma)=\psi_0(\sigma)\,B_{\chi,p}\,u_{\kvec}(\sigma)[\chi,p],\qquad
u_{\kvec}(\sigma)[\chi,p]=\sum_{\nvec}e^{-i\kvec\cdot\nvec}\,v_{\nvec}(\sigma)[\chi,p],
\label{eq:qp_amplitude_diag}
\end{equation}
where $u_\kvec$ is the Fourier-transformed environment of the single configuration $\tilde\sigma$. For $R$ not diagonal, every term of the sum is evaluated on a different configuration $\sigma^{(\nvec)}$, with its own amplitude $\psi_0(\sigma^{(\nvec)})$, and environment $v_{\nvec}\big(\sigma^{(\nvec)}\big)$. The number of forward passes in the worst case scenario, where all connected configurations $\sigma^{(\nvec)}$ are allowed, is equal to $N$.

In general, the states $\ket{\Phi_\kvec[B]}$ are not orthogonal to the ground state $|\psi_0\rangle$. While for $R\neq \delta$ this orthogonality follows from the difference in symmetry sector, for $R=\delta$ this has to be imposed.  We remove the component along $\ket{\psi_0}$ with the projector $\Pi$ of the main text,
\begin{equation}
\Pi \;=\; \mathbb{I}-\frac{\ket{\psi_0}\bra{\psi_0}}{\braket{\psi_0}{\psi_0}}
\;=\;\mathbb{I}-\frac{1}{\mathcal{Z}}\sum_{\sigma,\sigma'}\psi_0(\sigma)\,\overline{\psi_0(\sigma')}\,\ket{\sigma}\bra{\sigma'},
\qquad \mathcal{Z}=\sum_\sigma|\psi_0(\sigma)|^2 .
\label{eq:projector}
\end{equation}
Using Eq.~\eqref{eq:qp_amplitude_diag}, its action on the ansatz state reads
\begin{equation}
\big(\Pi\,\Phi_\kvec[B]\big)(\sigma)=\psi_0(\sigma)\,B_I\Big[u_\kvec(\sigma)_I-\frac{1}{\mathcal{Z}}\sum_{\sigma'}|\psi_0(\sigma')|^2\,u_\kvec(\sigma')_I\Big]
=\psi_0(\sigma)\,B_I\,\Delta u_\kvec(\sigma)_I,
\label{eq:P_on_phi}
\end{equation}
with $\Delta u_\kvec(\sigma)_I=u_\kvec(\sigma)_I-\avg{u_{\kvec,I}}$ and $\avg{\cdot}$ the average over $p(\sigma)=|\psi_0(\sigma)|^2/\mathcal{Z}$. For $R\neq\delta$ this projection is not necessary.

With the definition of these amplitudes, we can compute the effective matrices for the Rayleigh--Ritz quotient,
\begin{equation}
B^\dagger \Nk B=\sum_{\tilde{\sigma}} \big|\Pi\Phi_\kvec[B](\tilde{\sigma})\big|^2, \qquad
B^\dagger \Hk B=\sum_{\tilde{\sigma},\tilde{\sigma}'} \overline{\Pi\Phi_\kvec[B](\tilde{\sigma})}\,H_{\tilde{\sigma}\tilde{\sigma}'}\,\Pi\Phi_\kvec[B](\tilde{\sigma}').
\label{eq:rayleigh}
\end{equation}

Substituting Eq.~\eqref{eq:qp_amplitude_sum} and collecting $I=(\chi,p)$, we obtain
\begin{align}
(\Nk)_{IJ}&=\sum_{\tilde\sigma}\overline{\sum_{\nvec}e^{-i\kvec\cdot\nvec}\,\psi_0\big(\sigma^{(\nvec)}\big)\,v_{\nvec}\big(\sigma^{(\nvec)}\big)_I}\;\sum_{\mathbf m}e^{-i\kvec\cdot\mathbf m}\,\psi_0\big(\sigma^{(\mathbf m)}\big)\,v_{\mathbf m}\big(\sigma^{(\mathbf m)}\big)_J,
\label{eq:Nk_general}\\
(\Hk)_{IJ}&=\sum_{\tilde\sigma,\tilde\sigma'}\overline{\sum_{\nvec}e^{-i\kvec\cdot\nvec}\,\psi_0\big(\sigma^{(\nvec)}\big)\,v_{\nvec}\big(\sigma^{(\nvec)}\big)_I}\;H_{\tilde\sigma\tilde\sigma'}\sum_{\mathbf m}e^{-i\kvec\cdot\mathbf m}\,\psi_0\big(\sigma'^{(\mathbf m)}\big)\,v_{\mathbf m}\big(\sigma'^{(\mathbf m)}\big)_J,
\label{eq:Hk_general}
\end{align}
Note that the sum is performed over the excited state sector configurations $\tilde{\sigma}$, connected to the $\sigma^{(\nvec)}$ by the $R$ matrix inside $v_{\mathbf n}\big(\sigma^{(\mathbf n)}\big)$.

For $R=\delta$ the expression simplifies to the one in the main text:
\begin{align}
(\Nk)_{IJ}&=\sum_{\sigma}|\psi_0(\sigma)|^2\,\overline{\Delta u_\kvec(\sigma)_I}\,\Delta u_\kvec(\sigma)_J,
\label{eq:Nk_def}\\
(\Hk)_{IJ}&=\sum_{\sigma,\sigma'}\overline{\psi_0(\sigma)}\,\overline{\Delta u_\kvec(\sigma)_I}\,H_{\sigma\sigma'}\,\psi_0(\sigma')\,\Delta u_\kvec(\sigma')_J.
\label{eq:Hk_def}
\end{align}

To estimate the matrix elements of $\Hk$ and $\Nk$, we sample from the ground state distribution. 
\begin{equation}
p(\sigma) \;=\; \frac{|\psi_0(\sigma)|^2}{\mathcal{Z}},\qquad
\mathcal{Z} = \sum_\sigma |\psi_0(\sigma)|^2.
\end{equation}

This choice is arbitrary but natural, since the probability distribution already appears in the definition of $\Nk$ and $\Hk$, leading to

\begin{eqnarray}
    (\Nk)_{IJ} \approx \mathcal{Z}\, \mathbb{E}_{\sigma\sim p}\left[\overline{\Delta u_\kvec(\sigma)_I}\,\Delta u_\kvec(\sigma)_J\right],
    \label{eq:Neff_mc}
\end{eqnarray}
and
\begin{eqnarray}
    (\Hk)_{IJ} \approx \mathcal{Z}\, \mathbb{E}_{\sigma\sim p}\left[\overline{\Delta u_\kvec(\sigma)_I}\,\sum_{\sigma'}H_{\sigma\sigma'}\frac{\psi_0(\sigma')}{\psi_0(\sigma)}\,\Delta u_\kvec(\sigma')_J\right].
    \label{eq:Heff_mc}
\end{eqnarray}
As the matrices are estimated using the same samples, the common unknown normalization $\mathcal{Z}$ drops out in the GEVP and we can omit it.

\end{document}